\documentclass[journal]{IEEEtran}
\usepackage[T1]{fontenc}
\usepackage{amsmath,amssymb}
\usepackage{graphicx}
\usepackage{booktabs}
\usepackage{array}
\usepackage{url}
\usepackage[hidelinks]{hyperref}
\usepackage{balance}
\makeatletter
\g@addto@macro\UrlBreaks{\do\/\do\.\do\-}
\makeatother

\begin{document}

\title{Return on Technology: A TOGAF-Aligned Reference Architecture for AI-Enabled Digital Twins and Green Energy-as-a-Service}

\author{John~O.~(`Femi)~Abe\\[2pt]
Ablny Technologies AS, Norway\\
\texttt{john.abe@ablnytech.com}%
\thanks{Manuscript prepared December 2026. The architectural material in this paper synthesises applied work conducted across energy, process industry and urban infrastructure, presented in graduate and master-class teaching at Istanbul Technical University and at the University of Stavanger, and developed partly within European Union Horizon 2020 projects including RETROFEED (Grant Agreement 869939) and URBAN GreenUP (Grant Agreement 730426). Views and opinions expressed are those of the author only and do not necessarily reflect those of the European Union or the European Commission.}}

\maketitle

\begin{abstract}
Digitalisation of energy systems has become a matter of statutory obligation as much as of commercial strategy. European Union law sets binding 2030 targets for renewable penetration and energy efficiency, requires interoperable access to machine-generated data, assigns a smart-readiness rating to buildings, and classifies artificial-intelligence components of electricity, gas and heating infrastructure as high-risk. The investment case for the enabling layer of digital twins, data platforms and machine-learning pipelines nevertheless remains weakly articulated, because conventional return-on-investment appraisal is applied to individual projects and therefore omits data reuse, optionality, avoided compliance cost and learning effects that materialise only across a portfolio and over time. This paper consolidates a decade of applied architecture work into a single evaluable framework. It defines Return on Technology as a portfolio-level discounted measure decomposing benefit into operational, energy, carbon, compliance, availability and optionality components; presents a TOGAF-aligned reference architecture traced element by element to obligations drawn from European Commission instruments; specifies a cloud-native data and analytics realisation terminating in a Return on Technology engine; and reports evidence from European industrial and urban deployments, from the instantiation of the architecture in two commercial product lines, and from an illustrative quantification in which a 35\% increase in benefit raises the ratio by 0.48 whereas a 24-month delay in value realisation reduces it by 0.41 and eliminates payback within a ten-year horizon. Architectural decisions therefore dominate long-run returns, and compliance by design constitutes the earliest reliable source of quantifiable benefit.
\end{abstract}


\section{Introduction}
\label{sec:intro}

\IEEEPARstart{D}{igitalisation} of energy systems has been pursued for more than two decades, and the economic return on the associated expenditure remains contested. A recurrent pattern is observed across integrated energy companies, technology suppliers and transmission system operators: a business case is assembled around a single asset or workflow, such as a predictive-maintenance model for a rotating equipment fleet, the pilot performs as specified and is declared successful, and scaling is then deferred, because the benefit was quantified at the boundary of the pilot whereas the cost of the enabling layer, comprising sensor density, data contracts, identity management, model operations and assurance, is incurred at the level of the enterprise. The consequence is a systematic downward bias in the appraisal of digital investment, and a corresponding reluctance to fund the architectural work that determines whether digital capability compounds or decays.

The bias is methodological rather than technological, and it can be corrected by measurement. The correction proposed is a measure designated Return on Technology (RoT), defined as the discounted net benefit attributable to a technology capability, evaluated over its economic life and across the portfolio of use cases it serves, with benefit decomposed into operational, energy, carbon, compliance, availability and optionality components. RoT differs from conventional return on investment in three respects: it is assessed at the level at which the enabling layer is constructed rather than at that of the individual use case; it treats avoided compliance expenditure and reduced regulatory exposure as benefit, which is necessary where compliance is mandatory and evidence-based; and it treats the ability to defer or reconfigure future expenditure, hereafter optionality, as a valued cash flow rather than a qualitative consideration. Because an economic measure without an architectural referent is not operational, the measure is paired with a reference architecture expressed in the layered vocabulary of The Open Group Architecture Framework (TOGAF), in which a twin supplied by governed data products and orchestrated by an event backbone exhibits a different RoT from a functionally comparable twin reading from bespoke extracts.

\subsection{Policy Context}
\label{sec:policy}

The regulatory context has changed the status of energy digitalisation from an efficiency opportunity to a compliance obligation with a fixed timetable. The European Green Deal committed the Union to climate neutrality and to raised 2030 ambition, with a corresponding programme of legislative revision \cite{greendeal}. The recast Renewable Energy Directive sets a binding Union target of at least 42.5\% renewable energy in gross final energy consumption by 2030, with a collective endeavour towards 45\% \cite{red3}; the recast Energy Efficiency Directive requires a reduction in energy consumption of at least 11.7\% in 2030 relative to the 2020 Reference Scenario, corresponding to final energy consumption no greater than 763\,Mtoe and primary energy consumption no greater than 992.5\,Mtoe \cite{eed}; and the recast Energy Performance of Buildings Directive sets a trajectory towards a zero-emission building stock by 2050 and introduces a scheme for rating the smart readiness of buildings \cite{epbd}. Each instrument presupposes measurement at a granularity only digital systems deliver, so that compliance functions as an architectural requirement specification.

Three further instruments complete the frame. The Data Act establishes harmonised rules on fair access to and use of data, including the right of users of connected products to access data generated by their use and to share them with third parties of their choice \cite{dataact}. The Commission action plan on digitalising the energy system targets a competitive market for digital energy services and interoperability of energy data, platforms and services \cite{digitalise}, and the Common European Energy Data Space study elaborates the conditions under which such interoperability can be realised \cite{edspace}. The Artificial Intelligence Act establishes a risk-based regime in which artificial intelligence used as a safety component in the management and operation of critical infrastructure, explicitly including electricity, gas, heating and water, is classified as high-risk \cite{aiact}, so that a twin closing a control loop around generation, network operation or heat supply falls within a regulated assurance regime and must be architected accordingly from inception. Shared infrastructure is being established concurrently: Destination Earth targets a full digital twin of the Earth system by 2030 \cite{destine}, supplying environmental boundary conditions as authoritative external data, and the Net-Zero Industry Act strengthens the European manufacturing ecosystem for net-zero technologies \cite{nzia}, demand for which is equally demand for the digital layer that evidences their performance.

\subsection{Scope, Method and Contributions}
\label{sec:scope}

This paper is a synthesis and framework paper rather than the report of a single controlled experiment. It draws on applied architecture work conducted over a decade across upstream and downstream energy, energy-intensive process industry and urban infrastructure, in operating companies, technology providers and European Union research and innovation projects; on published outcomes of two such projects, RETROFEED, addressing variable, bio-based and circular feedstock in five energy-intensive sectors, and URBAN GreenUP, addressing nature-based solutions in front-runner cities \cite{retrofeed,retrofeedrib,urbangreenup}; and on the peer-reviewed IEEE and SPE literatures for technical claims concerning twin fidelity, data architecture and value realisation. The material has been subjected to expert scrutiny in graduate and master-class teaching at Istanbul Technical University and at the University of Stavanger.

The paper makes four contributions: a formalisation of Return on Technology as a portfolio-level, discounted, multi-component benefit measure with explicit treatment of value-realisation latency and optionality (Section~\ref{sec:rot}); a TOGAF-aligned reference architecture for digital-twin-enabled energy systems, organised into business, application, data and technology layers with governance and security treated as cross-cutting concerns and traced element by element to obligations arising from European Commission instruments (Section~\ref{sec:arch}); a data and analytics realisation of that architecture, with a control mapping that makes the compliance position of the twin explicit (Section~\ref{sec:data}); and an evidence synthesis from European industrial and urban deployments, an account of the instantiation of the architecture in two commercial product lines serving Norwegian Continental Shelf and agri-food stakeholders (Section~\ref{sec:instantiation}), and a worked illustration isolating the effect of value-realisation latency on payback (Section~\ref{sec:results}). Section~\ref{sec:related} situates the work within the IEEE and SPE literatures, Section~\ref{sec:limits} states limitations and a research roadmap, and Section~\ref{sec:conclusion} concludes.

\section{Related Work and the Gap Addressed}
\label{sec:related}

\subsection{Digital Twin Maturity, Fidelity and Value}

The digital twin literature has progressed from concept to taxonomy. Tao \emph{et al.} establish the twin as an integration of physical asset, virtual model, data and connection, identifying the coupling of cyber and physical spaces as the defining characteristic rather than simulation as such \cite{tao2019,tao2017}, and Fuller \emph{et al.} treat the twin as a sociotechnical system whose challenges include data quality and organisational readiness rather than modelling alone \cite{fuller2020}. Most directly relevant to the economic argument of this paper is the contribution of Rasheed \emph{et al.}, who enumerate eight categories of value that a twin can generate and argue for hybrid analysis and modelling combining physics-based and data-driven approaches \cite{rasheed2020}. Two of their observations are material: value accrues through improved collaboration and through personalisation of products and services, both portfolio-level effects that an asset-level business case cannot observe;

In wind energy, the literature has advanced furthest towards industrial practice: Fahim \emph{et al.} demonstrate a machine-learning twin for predictive modelling and power forecasting within a cloud framework \cite{fahim2022}, Stadtmann \emph{et al.} note that a twin may be created for a business objective at the level of a fleet rather than a single machine \cite{stadtmann2023}, and open-source frameworks have reduced the cost of the enabling layer \cite{digiwind2024}, which shifts differentiation towards data governance and the economics of reuse.

\subsection{Twins in Hydrocarbon Systems: The SPE Evidence Base}
\label{sec:spe}

The petroleum engineering literature supplies the longest industrial track record. Digital twins of wells and fields are routinely history-matched against instrument readings at nodal points from wellbore to tank farm and are used concurrently for production enhancement, integrity analytics and medium-term forecasting \cite{spe211105}. Virtual flow metering is instructive because the twin substitutes for physical measurement and therefore carries an assurance burden that is economic before it is technical \cite{spe216731}. In drilling, twins have been applied to development operations with an explicit account of the transition from pilot to programme \cite{spe202795}; in gas storage, to leak detection and quantification, a safety-critical function in which value is inseparable from validated accuracy \cite{spe214357}. Recent work links twin accuracy explicitly to energy-efficiency and decarbonisation outcomes \cite{spe215990}, which is the conceptual bridge to the present paper.

The SPE literature also establishes precedent for domain-specific return measures that normalise value against the expenditure that produces it. Brannon and Starks evaluate stimulation treatments in terms of return on fracturing investment, and demonstrate that increasing effective fracture area through larger treatments raises stimulation cost, with negative implications for that return unless accompanied by a commensurate increase in the value of incremental well productivity \cite{brannon2009}; the structure of that argument, in which the numerator is an incremental value and the denominator the expenditure required to obtain it, is the structure adopted here, the difference lying in the unit of expenditure, which is technology capability rather than well intervention. The practitioner literature states the corresponding failure mode directly: Halsey holds that digital transformation must be value-driven and that data are not the new oil \cite{halsey2024}. That principle requires a measure capable of observing value where it actually arises, and RoT is intended to supply one.

\subsection{The Gap}

Three gaps emerge. The first is a level-of-analysis gap: twin value is documented at asset or use-case level and twin architecture at platform level, but the two are rarely joined, so the same architectural pattern is justified case by case and its reuse value is not counted. The second is a compliance-value gap: obligations are treated as constraints whose satisfaction is a cost, whereas in a mandatory and evidence-based regime the marginal cost of demonstrating compliance through a twin rather than through manual audit is frequently negative, a position the Artificial Intelligence Act makes unavoidable for control-loop applications \cite{aiact}. The third is an evidence-type gap: techno-economic claims in the twin literature are typically illustrative or vendor-reported, and where public programmes publish verified outcomes those outcomes are rarely connected to an architecture, so the architectural choices that produced them cannot be identified. This paper connects published programme outcomes to architectural elements and states explicitly where the connection is inferential rather than demonstrated.

\section{Return on Technology: Definition, Formalism and Measurement}
\label{sec:rot}

\begin{figure*}[!t]
\centering
\includegraphics[width=\textwidth]{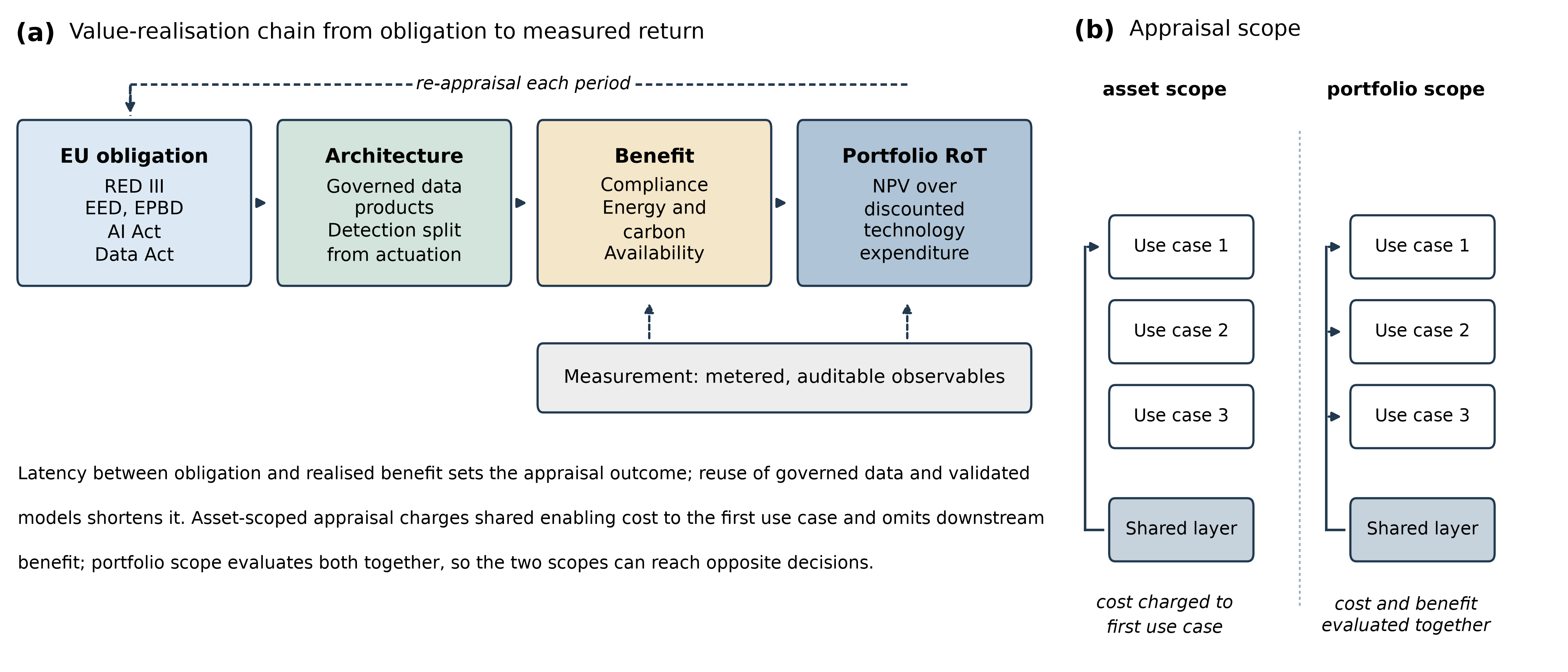}
\caption{Value realisation and appraisal scope. (a) The chain from European Union obligation through architectural response and realised benefit to portfolio Return on Technology, re-appraised each period (dashed) with measurement recorded as a by-product of operation. (b) An asset-scoped appraisal charges the shared enabling layer to the first use case and rejects it, whereas a portfolio-scoped appraisal evaluates cost and benefit across the use cases the layer serves.}
\label{fig:scope}
\end{figure*}

\subsection{Limitations of Return on Investment for Enabling Technology}

Return on investment presumes that the asset is the unit of value, that benefits are attributable to it and that the investment is discretionary; enabling technology violates all three. Its costly components, comprising identity and access management, data contracts, the lakehouse, the event backbone, model operations and assurance evidence, are shared, so charging them to the first use case renders that case marginal and every later case apparently free (Fig.~\ref{fig:scope}), with the result that the layer is never funded and each use case reconstructs a fraction of it inefficiently. Part of the benefit is also avoided regulatory penalty and avoided audit cost, which accrues whether or not the organisation elects to recognise it; and the value of the layer lies in the capabilities it makes available subsequently, which an appraisal scoped to a single use case is constructed to exclude.

\subsection{Definition}

A technology capability $k$ serves a portfolio of use cases $\mathcal{U}(k)$ over an economic life $T$ at discount rate $r$. Let $B_t^{(k)}$ denote the incremental benefit attributable to $k$ in period $t$, $C_t^{(k)}$ the incremental operating and sustaining cost of $k$ in period $t$, and $I_0^{(k)}$ the initial investment. The Return on Technology of capability $k$ is defined as
\begin{equation}
\mathrm{RoT}^{(k)} \;=\; \frac{\displaystyle \mathrm{NPV}^{(k)}}{\displaystyle I_0^{(k)} + \sum_{t=1}^{T}\frac{C_t^{(k)}}{(1+r)^t}},
\label{eq:rot}
\end{equation}
where
\begin{equation}
\mathrm{NPV}^{(k)} \;=\; -I_0^{(k)} + \sum_{t=1}^{T}\frac{B_t^{(k)}-C_t^{(k)}}{(1+r)^t}.
\label{eq:npv}
\end{equation}

RoT is therefore a discounted profitability index expressed per unit of discounted technology expenditure: a capability with $\mathrm{RoT}=0$ returns exactly its risk-adjusted cost of capital, and one with $\mathrm{RoT}=1$ returns twice the present value of the resources it consumes. The normalisation permits comparison between a lightweight forecasting service and a full twin platform, and penalises architectures whose sustaining cost grows without bound, the characteristic failure of bespoke data pipelines.

\subsection{Benefit Decomposition}

The substance of the measure lies in the decomposition of $B_t$, written as
\begin{equation}
B_t \;=\; B^{\mathrm{op}}_t + B^{\mathrm{en}}_t + B^{\mathrm{CO_2}}_t + B^{\mathrm{com}}_t + B^{\mathrm{av}}_t + B^{\mathrm{opt}}_t ,
\label{eq:benefit}
\end{equation}
with the terms defined as follows. Operational benefit $B^{\mathrm{op}}$ comprises reduced non-productive time, reduced maintenance intervention, reduced chemical and fuel consumption, and yield or throughput improvement; it is the term conventional business cases capture and generally the smallest of the six. Energy benefit $B^{\mathrm{en}}$ is the monetised reduction in energy consumption or cost at the metered boundary, valued at the marginal procurement or market price and net of rebound effects, and it is the term against which the efficiency obligations of \cite{eed} are evidenced. Carbon benefit $B^{\mathrm{CO_2}}$ monetises avoided emissions through a compliance market price, an internal shadow price or a contractual abatement obligation, and its valuation basis is an explicit input rather than a modelling assumption, since it is the parameter on which such cases most often fail scrutiny.

Compliance benefit $B^{\mathrm{com}}$ is the avoided cost of demonstrating conformity by other means, comprising manual audit, duplicated reporting, conservative over-design and the expected cost of non-conformity weighted by its probability; given the obligations of Section~\ref{sec:policy} it is frequently the earliest and most reliable contributor to RoT, because it is incurred on a statutory timetable and is therefore independent of organisational adoption. Availability benefit $B^{\mathrm{av}}$ monetises improved availability and reduced unplanned outage duration, including the option value of earlier warning. Optionality benefit $B^{\mathrm{opt}}$ captures the value of decisions that the capability makes available without obliging them, such as deferral of a capital upgrade, repowering rather than replacement, feedstock substitution or participation in a flexibility market. It is valued by scenario weighting,
\begin{equation}
B^{\mathrm{opt}}_t \;=\; \sum_{s\in\mathcal{S}} p_s\, \Delta V_{s,t} \;-\; \bar{V}_t ,
\label{eq:opt}
\end{equation}
where $\Delta V_{s,t}$ is the incremental value under scenario $s$ with probability $p_s$ and $\bar{V}_t$ is the value of the decision taken without the capability. Equation~\eqref{eq:opt} is deliberately conservative: it credits only the excess value of better-informed decisions, not the gross value of the decisions themselves.

\subsection{Value-Realisation Latency and Payback}

Benefit realisation is delayed by the time required to remediate sensor and data quality, commission and validate models, change operating processes and obtain assurance approval where the twin informs a safety or compliance function; these activities are sequentially dependent and individually schedule-risky. The delay is represented by writing the benefit stream of capability $k$ as
\begin{equation}
B_t^{(k)} \;=\; \beta^{(k)}\,\phi\!\left(t-\tau^{(k)}\right),
\label{eq:latency}
\end{equation}
where $\tau^{(k)}$ is the value-realisation latency expressed in periods, $\beta^{(k)}$ is the steady-state benefit rate and $\phi(\cdot)$ is a monotone ramp with $\phi(u)=0$ for $u<0$ and $\phi(u)\to 1$ as $u$ increases. Because \eqref{eq:rot} is monotonically decreasing in $\tau^{(k)}$ for fixed $\beta^{(k)}$, latency and benefit magnitude are not interchangeable, and the sensitivity of RoT to latency is the quantity of practical interest. The discounted payback period is correspondingly defined as
\begin{equation}
P^{*} \;=\; \min\Bigl\{\, n \;:\; \sum_{t=1}^{n}\frac{B_t-C_t}{(1+r)^t} \;\geq\; I_0 \Bigr\}.
\label{eq:payback}
\end{equation}

A capability with a high steady-state benefit and a three-year latency can exhibit a lower RoT than a capability with a modest benefit that pays within eighteen months, and the difference is predominantly architectural: architectures that reuse governed data products and validated model patterns shorten $\tau^{(k)}$, whereas architectures that begin each deployment with a bespoke data extract lengthen it.

RoT is reported as a distribution rather than a point estimate: uncertainty in energy prices, carbon valuation, benefit ramp, sustaining cost and latency is propagated by Monte Carlo sampling, and the median, interquartile range and probability that RoT exceeds the threshold, $\Pr(\mathrm{RoT}\geq\rho)$, are reported, which converts a discussion of a point estimate into an assessment of downside exposure. Table~\ref{tab:metrics} summarises the metric set.

\begin{table*}[!t]
\caption{Return on Technology Metric Set, Definitions and Intended Use}
\label{tab:metrics}
\centering
\begin{tabular}{@{}>{\raggedright\arraybackslash}p{0.16\textwidth}>{\raggedright\arraybackslash}p{0.34\textwidth}>{\raggedright\arraybackslash}p{0.42\textwidth}@{}}
\toprule
\textbf{Metric} & \textbf{Definition} & \textbf{Intended use and caution} \\
\midrule
Net present value, $\mathrm{NPV}$ & Discounted sum of incremental net benefit over economic life, \eqref{eq:npv}. & Absolute value test. Sensitive to boundary definition; the treatment of shared cost must be stated. \\
Return on Technology, $\mathrm{RoT}$ & $\mathrm{NPV}$ per unit of discounted technology expenditure, \eqref{eq:rot}. & Ranking and sequencing across heterogeneous capabilities. Not comparable across differing risk classes without adjustment of $\rho$. \\
Discounted payback, $P^{*}$ & Earliest period at which cumulative discounted net benefit recovers $I_0$, \eqref{eq:payback}. & Liquidity and latency test; the metric most sensitive to architectural quality. \\
Internal rate of return, $\mathrm{IRR}$ & Discount rate at which $\mathrm{NPV}=0$. & Comparability with corporate hurdle rates. Unreliable when cash-flow signs alternate, as with phased platforms. \\
Benefit-to-cost ratio & Discounted benefit divided by total cost of ownership. & Communication with non-financial stakeholders. Coarse; not a decision rule. \\
Probability of threshold & $\Pr(\mathrm{RoT}\geq\rho)$ from Monte Carlo propagation. & Risk-adjusted decision under uncertainty; replaces single-point justification. \\
Latency to first benefit & Months from investment approval to first validated, auditable benefit. & Direct proxy for architectural reuse; leading indicator of realised $\mathrm{RoT}$. \\
\bottomrule
\end{tabular}
\end{table*}

\section{A TOGAF-Aligned Reference Architecture for Twin-Enabled Energy Systems}
\label{sec:arch}

\subsection{Rationale for an Enterprise Architecture Framework}

Digital twin research has produced adequate reference models for the twin itself, comprising the asset, its virtual counterpart, the data that bind them and the services that consume them \cite{tao2019,rasheed2020}, but less on the position of the twin within an enterprise. That question is not academic: in operating companies the twin competes for funding with enterprise resource planning and operational technology refresh, consumes identity, network and data services owned elsewhere, and produces evidence consumed by compliance, finance and assurance functions holding their own accountabilities, so that a twin architected as an application rather than as an enterprise capability is typically funded once and sustained poorly.

The architecture is therefore expressed in the layered vocabulary of TOGAF, comprising business, application, data and technology architecture. Two instantiations are presented: a sector-neutral digital twin architecture for energy operations (Fig.~\ref{fig:togaf}) and a service-oriented architecture for green energy delivered as a service (Fig.~\ref{fig:geaas}). They share a data layer and a governance model and differ in business architecture; the commercial instantiation of both is described in Section~\ref{sec:instantiation}.

\subsection{Business Architecture: Capabilities, Actors and Obligations}

\begin{figure*}[!t]
\centering
\includegraphics[width=0.90\textwidth]{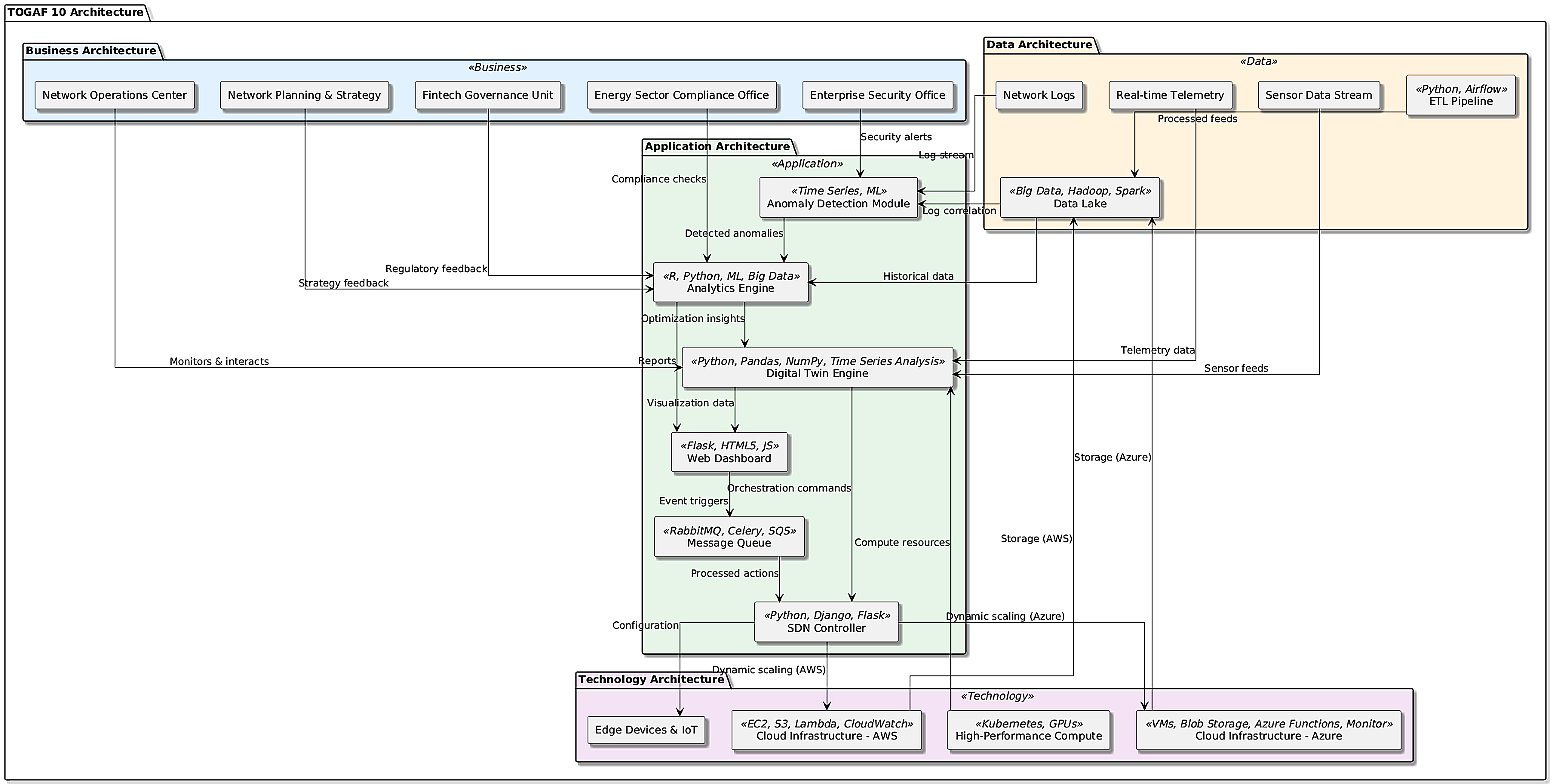}
\caption{TOGAF-aligned digital twin architecture for energy operations, showing the four architecture domains and the principal information flows between them. Business architecture (top left) comprises the network operations centre, planning and strategy, financial governance, energy-sector compliance and enterprise security. Data architecture (top right) supplies network logs, real-time telemetry and sensor streams through an extract-transform-load pipeline into a distributed data lake. Application architecture (centre) implements anomaly detection on time series and machine-learning models, an analytics engine, a time-series-based twin engine, a web dashboard, an event-driven message queue and a software-defined network controller. Technology architecture (bottom) provides edge and IoT devices, hyperscale cloud compute, containerised high-performance compute and managed cloud storage. Governance and security are enforced orthogonally across all domains rather than within any single domain.}
\label{fig:togaf}
\end{figure*}

The business architecture in Fig.~\ref{fig:togaf} is organised around five actors that a twin-enabled energy operator must reconcile: the network operations centre, responsible for real-time operation and therefore for the most demanding latency and availability requirements; network planning and strategy, which consumes the scenario capability of the twin and is the principal beneficiary of optionality value; a governance unit with financial accountabilities, which owns the economic appraisal and therefore the RoT computation; an energy-sector compliance office, which owns the evidence that statutory obligations are satisfied; and an enterprise security office, which owns identity, encryption and the security posture of the whole. These consumers impose incompatible requirements: determinism in operations, high-fidelity simulation in planning and multi-year immutability for compliance. 

The architectural significance of this enumeration is that the twin has four classes of consumer with four incompatible non-functional requirements: operations requires determinism and sub-second response, planning requires high-fidelity simulation and tolerates response times of minutes, compliance requires immutability, provenance and reproducibility over years, and security must constrain all three without becoming a bottleneck. A twin designed for one consumer and extended to the others accumulates architectural debt at the boundaries between these classes, which is why they are defined explicitly here rather than discovered during integration.

\subsection{Application Architecture: Separation of Detection, Analysis, Simulation and Control}

The application layer in Fig.~\ref{fig:togaf} is partitioned into four capability bands, and the partition is the most consequential architectural decision represented in the figure.

The first band is detection. A time-series and machine-learning anomaly detection module consumes telemetry and log streams and emits detected anomalies. Its output constitutes an assertion about the physical asset and is therefore the component most exposed to the assurance requirements of \cite{aiact} when it triggers an operational response; separating detection from actuation allows the assertion to be logged, reviewed and overridden. The second band is analysis. An analytics engine combines the anomaly stream with historical data to produce optimisation insight and regulatory feedback, and the hybrid construction argued by Rasheed \emph{et al.} \cite{rasheed2020} is realised as a design rule: the engine must return a physically admissible answer when data are missing and must attribute any recommended set-point change either to a modelled mechanism or to an empirical association with a stated validity domain. The third band is simulation and twin representation. A time-series analysis and twin engine maintains the virtual asset state and supports scenario execution, and its separation from the analytics engine allows planning to execute counterfactual scenarios without perturbing the operational analytics path, the architectural precondition for the optionality benefit of \eqref{eq:opt}. The fourth band is orchestration and control. An event-driven message queue mediates between analytical outputs and any action, and a network controller applies configuration; the queue is the mechanism by which a recommendation becomes an auditable and replayable transaction, and what permits a human authorisation step to be inserted without redesign where the application falls within a regulated assurance regime.

\subsection{Data Architecture: Three-Tier Refinement and Its Consequences}

The data architecture in Figs.~\ref{fig:togaf} and~\ref{fig:rotarch} is organised as a refinement pipeline: raw data are landed without transformation, curated data are validated and conformed to shared semantics, and optimised data are materialised for specific analytical access patterns. The distinction is functional rather than stylistic. Raw retention renders reproducibility possible and therefore renders compliance evidence defensible; curated conformance renders reuse possible and therefore renders RoT positive at the portfolio level; and optimised materialisation renders latency acceptable and therefore renders operational use cases viable. Two consequences follow, and both are commonly misjudged. Storage cost is not the cost driver, since the cost driver is the maintenance of conformance logic across a growing number of sources, which is why data contracts and semantic governance are architectural rather than administrative concerns.

\begin{figure*}[!t]
\centering
\includegraphics[width=0.90\textwidth]{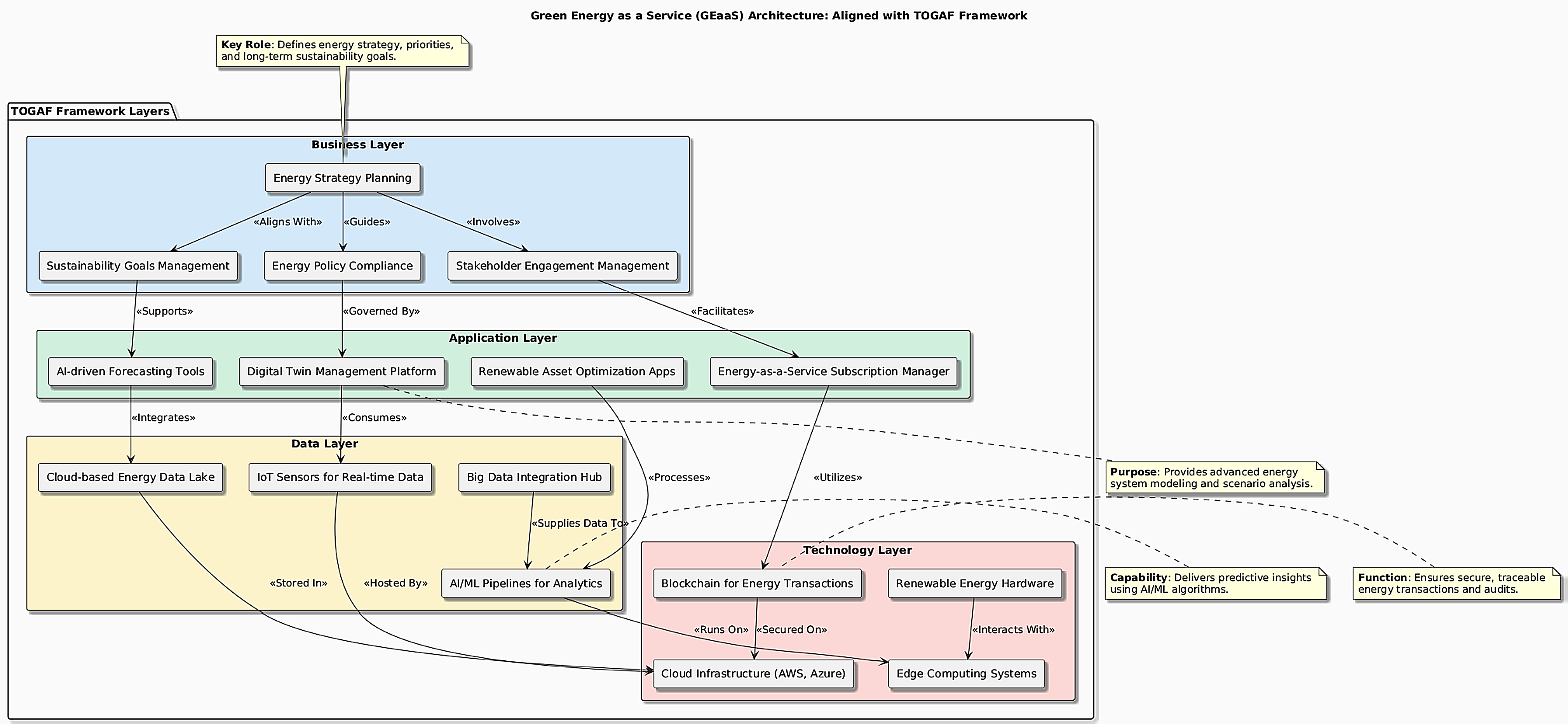}
\caption{Green Energy-as-a-Service architecture aligned to the TOGAF framework. The business layer addresses energy strategy planning, sustainability goals monitoring, energy policy compliance and stakeholder engagement management. The application layer comprises AI-driven forecasting tools, a digital twin management platform, renewable asset optimisation applications and an energy-as-a-service subscription manager. The data layer combines a cloud-based energy data lake, IoT sensor streams for real-time data, a big-data integration hub and AI/ML analytics pipelines. The technology layer comprises distributed-ledger infrastructure for energy transactions, renewable energy hardware, cloud infrastructure and edge computing systems. Annotations record the key role, purpose, capability and function that justify the inclusion of each layer.}
\label{fig:geaas}
\end{figure*}

\subsection{Green Energy-as-a-Service: A Business Architecture for Shared Value}

Fig.~\ref{fig:geaas} presents a second instantiation in which the business architecture is that of a provider rather than an operator. The proposition is that an energy consumer, increasingly including small and medium-sized enterprises for which direct investment in generation, storage and control is neither affordable nor operationally sensible, purchases an outcome rather than an asset: a contracted quantity of green energy, a contracted emissions reduction or a contracted level of resilience, delivered through a combination of on-site and contracted assets and coordinated by a digital platform.

The architecture renders the economics of that proposition legible. The application layer contains an energy trading capability, a digital twin management platform, renewable asset optimisation applications and a subscription manager for the service itself. The coexistence of trading with optimisation distinguishes a service model from an asset model: the provider monetises flexibility and imbalance as well as energy, the twin rendering the position visible in time to act upon it, while the subscription manager converts physical performance into a contractual obligation and therefore generates the evidence base for compliance and assurance of the service itself. The data layer is more demanding than in the operator case, because the provider federates data across sites it does not own. This is where \cite{dataact} becomes an architectural constraint rather than a legal abstraction: the right of users of connected products to access and share data implies a data architecture in which access rights are expressed as enforceable policy at the point of access rather than as contractual undertakings in a schedule, and the governance and security layer of Fig.~\ref{fig:rotarch} realises that requirement.

\subsection{Technology Architecture and the Edge--Cloud Partition}

The technology layer distributes computation deliberately. Edge and IoT devices perform acquisition, local filtering and, where latency or safety requires it, local inference; hyperscale cloud provides elastic analytics, long-term storage and the training environment; containerised high-performance computing supports simulation workloads whose cost profile differs from that of interactive analytics; and managed storage and serverless functions provide durability and event handling. The partition is an economic decision as much as a technical one and is frequently made without explicit justification. Inference that must complete in milliseconds is necessarily located at the edge, where the cost of assurance is high because each node constitutes both an attack surface and a configuration management obligation; inference that may complete in seconds belongs in the cloud, where it can be updated centrally and cost scales with use.

\subsection{Traceability from Obligation to Architecture}

Table~\ref{tab:trace} states the central analytical step of this section: each obligation drawn from a European Commission instrument is associated with an architectural response and with the benefit component of \eqref{eq:benefit} in which its value is recognised, which bridges the regulatory frame of Section~\ref{sec:policy} and the economic frame of Section~\ref{sec:rot}. Where an obligation is satisfied by an architectural element that would be constructed for operational reasons in any case, the marginal compliance cost is low; where the obligation requires an element with no operational justification, the compliance cost is material and is recorded as such.

\begin{table*}[!t]
\caption{Traceability from European Union Obligations to Architectural Response and Recognised Benefit}
\label{tab:trace}
\centering
\small
\begin{tabular}{@{}>{\raggedright\arraybackslash}p{0.19\textwidth}>{\raggedright\arraybackslash}p{0.30\textwidth}>{\raggedright\arraybackslash}p{0.30\textwidth}>{\raggedright\arraybackslash}p{0.13\textwidth}@{}}
\toprule
\textbf{Instrument} & \textbf{Obligation or requirement} & \textbf{Architectural response} & \textbf{Benefit term} \\
\midrule
Renewable Energy Directive, recast \cite{red3} & Binding Union target of at least 42.5\% renewables in gross final energy consumption by 2030, with collective endeavour towards 45\%. & Forecast and flexibility services at connection level; twin-based curtailment and dispatch optimisation; traceable renewable attribute accounting in the curated data tier. & $B^{\mathrm{en}}$, $B^{\mathrm{opt}}$ \\
Energy Efficiency Directive, recast \cite{eed} & At least 11.7\% reduction in energy consumption by 2030 relative to the 2020 Reference Scenario, implying final energy consumption no greater than 763\,Mtoe. & Metered, attributable and auditable savings: conformed energy data products, measurement and verification logic in the analytics engine, immutable raw retention for audit. & $B^{\mathrm{en}}$, $B^{\mathrm{com}}$ \\
Energy Performance of Buildings Directive, recast \cite{epbd} & Trajectory to a zero-emission building stock by 2050; scheme for rating the smart readiness of buildings. & Building-level twin with structured service description; automation and control telemetry as first-class data products; rating evidence generated from the twin rather than assembled manually. & $B^{\mathrm{com}}$, $B^{\mathrm{en}}$ \\
Data Act \cite{dataact} & Users of connected products may access data generated by their use and share them with third parties of their choice. & Policy-based access control at the data product boundary; portability and export interfaces; consent and entitlement state held with the data rather than in the application. & $B^{\mathrm{com}}$, $B^{\mathrm{opt}}$ \\
Digitalising the energy system action plan \cite{digitalise}; Common European Energy Data Space \cite{edspace} & Competitive market for digital energy services; interoperability of energy data, platforms and services. & Shared semantics and data contracts; open interfaces; federation rather than consolidation of data across organisational boundaries. & $B^{\mathrm{opt}}$ \\
Artificial Intelligence Act \cite{aiact} & Artificial intelligence used as a safety component in the operation of critical infrastructure, including electricity, gas, heating and water, is high-risk and subject to corresponding requirements. & Separation of detection from actuation; event-mediated, auditable action path; model provenance, versioning and evaluation evidence retained; human authorisation gate where required. & $B^{\mathrm{com}}$, $B^{\mathrm{av}}$ \\
Net-Zero Industry Act \cite{nzia} & Framework to strengthen the European manufacturing ecosystem for net-zero technologies, including measures for energy-intensive industry decarbonisation projects. & Performance evidence generated by the twin as a by-product of operation, supporting project qualification and performance reporting. & $B^{\mathrm{com}}$, $B^{\mathrm{CO_2}}$ \\
Destination Earth \cite{destine} & Development of a highly accurate digital twin of the Earth system, with a full twin targeted by 2030. & Ingest and reconcile externally curated environmental and climate boundary conditions; separate authoritative external data from internally observed data in the refinement pipeline. & $B^{\mathrm{opt}}$, $B^{\mathrm{av}}$ \\
\bottomrule
\end{tabular}
\end{table*}

\section{Data, Analytics and the RoT Engine as Architectural Components}
\label{sec:data}

\subsection{Rationale for Embedding Economic Appraisal in the Architecture}

\begin{figure*}[!t]
\centering
\includegraphics[width=0.92\textwidth,height=0.56\textheight,keepaspectratio]{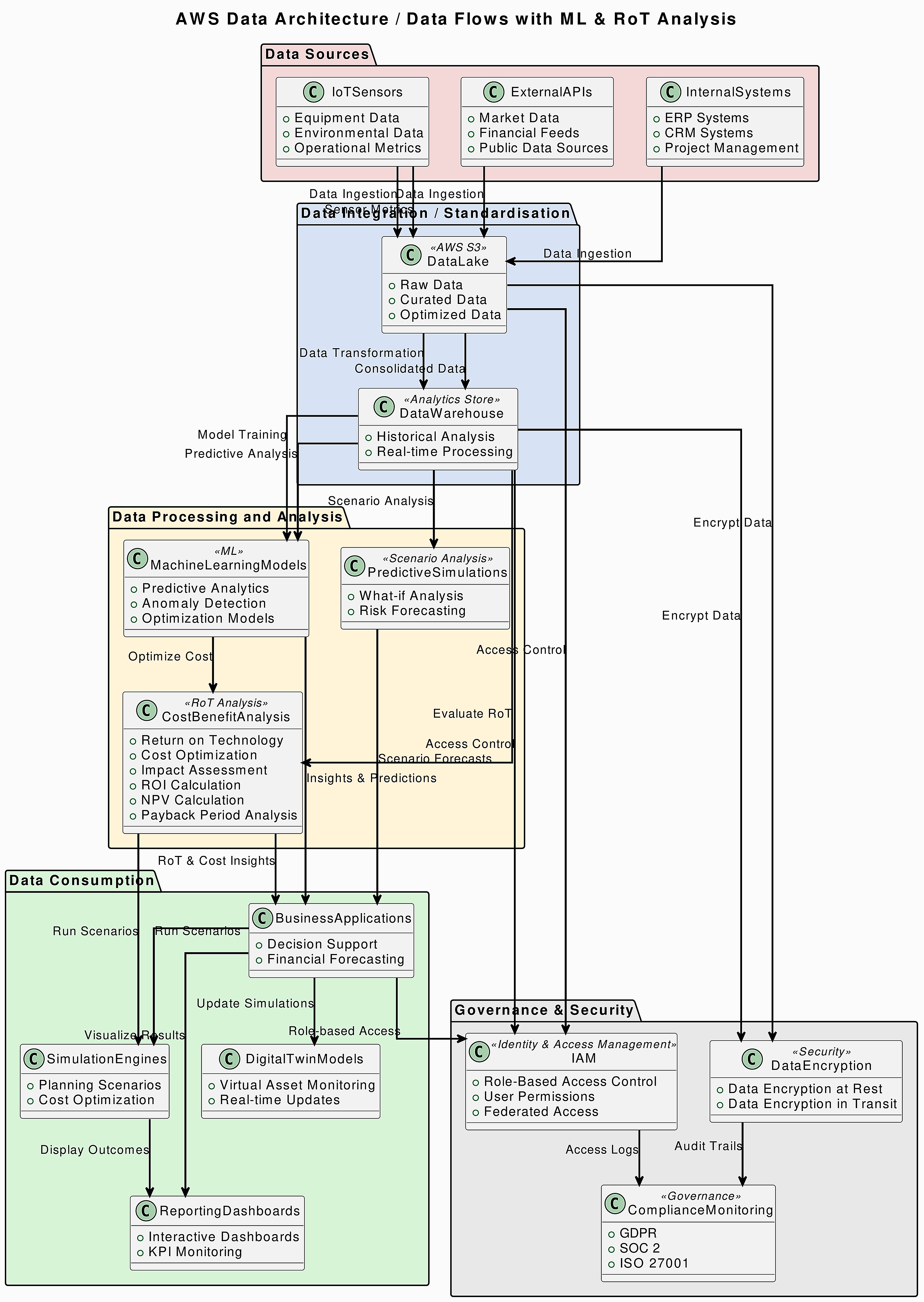}
\caption{Cloud-native data architecture and information flows for machine learning and Return on Technology analysis. Sources comprise internal enterprise systems (enterprise resource planning, customer relationship management and project management), external interfaces (market data, financial feeds and public data sources) and IoT telemetry (equipment, environmental and operational metrics). Integration and standardisation land raw, curated and optimised data in object storage and materialise an analytics store supporting both historical analysis and real-time processing. Processing comprises machine-learning models for predictive analytics, anomaly detection and optimisation; a Return on Technology analysis component performing cost-benefit, impact, net present value, return on investment and payback computation; and a scenario analysis component for predictive simulation, what-if analysis and risk forecasting. Consumption comprises business applications, reporting dashboards, digital twin models and simulation engines. Identity and access management, encryption and compliance monitoring are applied across all bands.}
\label{fig:rotarch}
\end{figure*}

Conventional practice computes a business case once, at approval, and subsequently measures delivery against it. That practice is inconsistent with a capability whose benefit depends on reuse: where the value of a twin depends on the number of use cases that draw on its conformed data, the value must be observed continuously and where the data reside, which is within the platform. Fig.~\ref{fig:rotarch} presents a realisation in which economic appraisal is an architectural component rather than a document. The figure comprises five horizontal bands, namely sources, integration and standardisation, processing and analysis, consumption, and governance and security. The RoT analysis component resides in the processing band alongside machine learning and scenario analysis and consumes the same conformed data as the operational analytics, so that cost, benefit and scenario assumptions are versioned with the models to which they refer, and a change in energy price or carbon valuation propagates to the appraisal without a manual exercise.

\subsection{Ingestion, Conformance and Three-Tier Refinement}

The integration band implements the three-tier refinement described in Section~\ref{sec:arch}, comprising raw landing, curated conformance and optimised materialisation, with an analytics store overlaid. Two design rules apply. First, conformance is expressed as a contract rather than as code: a data product publishes its schema, semantics, quality thresholds and owner, consumers bind to the contract, and changes are notified and versioned. Without this discipline the cost of maintaining $n$ consumers against $m$ sources approaches $n\times m$, which is the mechanism underlying the observation in Section~\ref{sec:rot} that sustaining cost rather than capital cost determines long-run RoT. Second, raw data are retained immutably, justified immediately by regulation, since an efficiency claim or a safety case that cannot be reproduced from raw observations is not evidence, and economically by optionality, since models conceived subsequently require history captured earlier.

\subsection{Machine Learning, Scenario Analysis and the Twin}

The processing band contains three analytical capabilities whose relationship is frequently misconstrued. Machine learning produces predictive analytics, anomaly detection and optimisation; scenario analysis produces predictive simulation, what-if analysis and risk forecasting; and twin models, in the consumption band, maintain the virtual representation of the asset. The twin is the integrating structure, and machine learning and scenario analysis are methods operating within it. A twin that is merely a machine-learning model with a user interface fails the hybrid-robustness test described by Rasheed \emph{et al.} \cite{rasheed2020}, since it extrapolates beyond its training envelope, which for an energy asset is the normal operating condition rather than an exception, whereas a purely physics-based twin fails the cost test, because high-fidelity simulation of every asset in a fleet is not affordable. The economically rational construction is a physics-anchored model with data-driven correction, whose architectural requirement is separability, so that the physics can be validated independently of the correction and the combination remains defensible to an assurance function.

\subsection{The RoT Analysis Component}

The RoT analysis component computes the quantities defined in Section~\ref{sec:rot} from platform-resident data, comprising cost-benefit analysis, impact assessment, return on technology, return on investment, net present value, payback period and cost optimisation. Its inputs are metered benefit, booked cost, contracted prices, carbon valuation, scenario probabilities and latency observations; its outputs are the RoT distribution for each capability and for the portfolio, with the sensitivity of that distribution to each input. The architectural significance is that the capability becomes self-evidencing: because the platform that delivers the operational benefit also records the metered baseline and the post-intervention performance, the measurement and verification logic required to substantiate an efficiency claim under \cite{eed} is a by-product of operation rather than a separate annual exercise. This is why the compliance benefit term $B^{\mathrm{com}}$ in \eqref{eq:benefit} is a quantified quantity rather than a qualitative allowance.

\subsection{Governance and Security as Cross-Cutting Controls}

The governance and security band in Fig.~\ref{fig:rotarch} comprises identity and access management with role-based access control and federated access, encryption at rest and in transit, and compliance monitoring. These controls are orthogonal to the horizontal bands, receiving access-control and encryption flows from every band rather than occupying a position in the sequence. The orthogonality is functional. Federated access permits a service provider operating under the model of Fig.~\ref{fig:geaas} to reach data at customer sites without consolidating them, and is the technical form of the access right established in \cite{dataact}. Compliance monitoring converts an assertion of conformity into a continuously evidenced fact and, within the scope of \cite{aiact}, retains model provenance, evaluation results and human oversight records.

\section{Digital Product Development and Human--Artificial Intelligence Collaboration}
\label{sec:product}

\begin{figure}[!t]
\centering
\includegraphics[width=0.82\columnwidth]{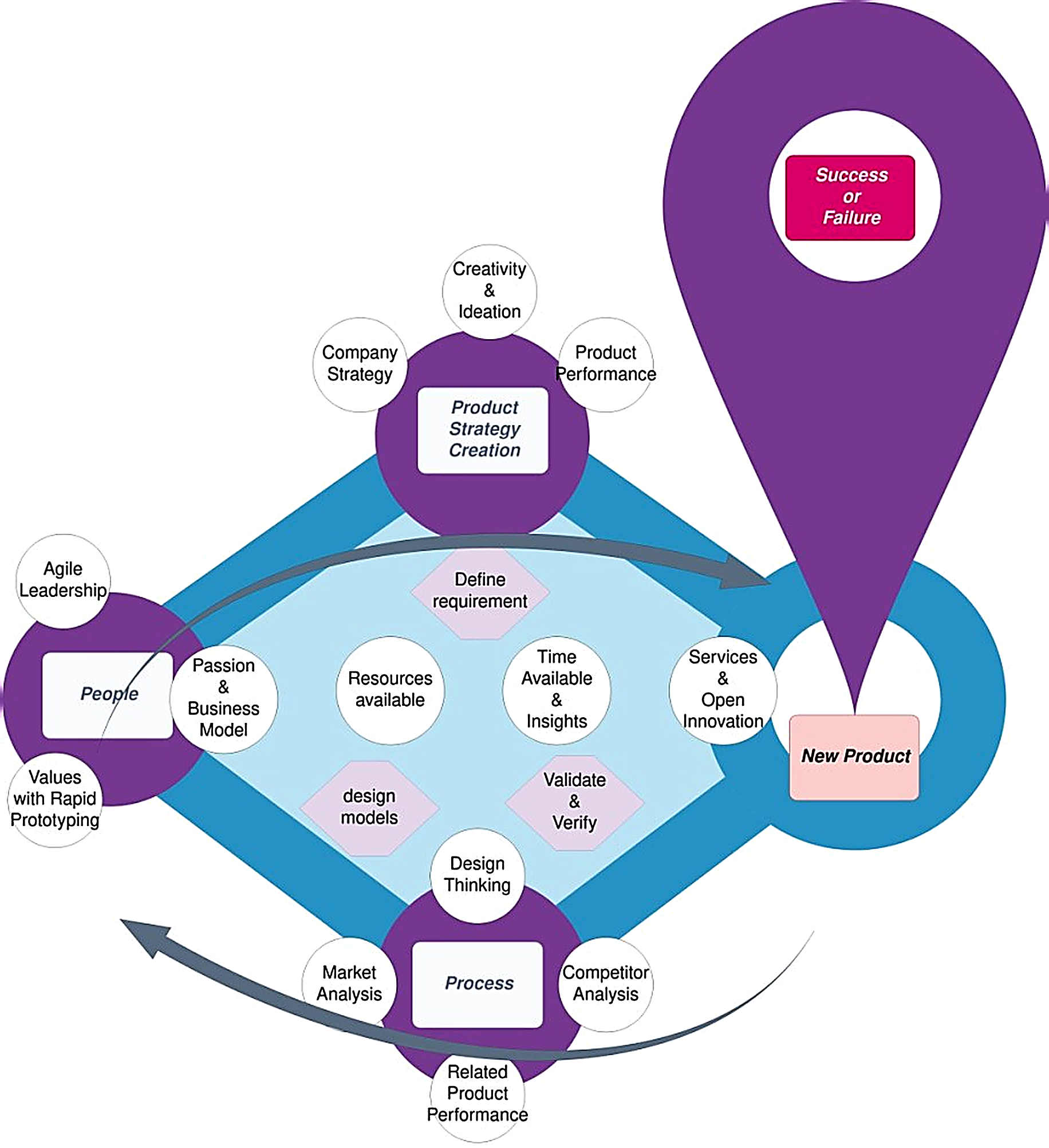}
\caption{Digital product development model. Three intersecting domains, namely people, process and product strategy creation, enclose an execution set comprising requirement definition, resource and time availability, insight, design models, validation and verification, design thinking, and open innovation with services. Surrounding factors include agile leadership, values with rapid prototyping, passion and business model, market and competitor analysis, related product performance, company strategy, creativity and ideation, and product performance. The outcome is assessed as success or failure of the new product, closing the loop to strategy.}
\label{fig:product}
\end{figure}

Fig.~\ref{fig:product} presents the product development model that has informed the service architectures described in this paper, represented as three intersecting domains, namely people, process and product strategy creation, enclosing an execution set and surrounded by an assessment of outcome. Two features are relevant here. The model treats strategy creation as a governed activity conditioned by company strategy, creativity and ideation, and by measured product performance, so that strategy is subject to feedback from delivered performance rather than fixed at inception; and it locates the determination of success or failure outside the development loop, as an outcome to be assessed rather than a conclusion to be declared. That discipline is the one the RoT framework imposes on technology investment, since the outcome is measured against a baseline established before the intervention and not by the party that advocated it.

A digital twin modifies this model at three points, each with an economic consequence that the RoT decomposition captures. It modifies validation and verification, since validation becomes continuous rather than a discrete phase conducted on prototypes, and is conducted against the operating history of comparable assets, which reduces the latency term $\tau^{(k)}$ of \eqref{eq:latency} because products attain validated status sooner. It modifies resource and time availability, since scenario capability permits a design space to be evaluated before physical resource is committed, the value of which is optionality as represented by \eqref{eq:opt}. And it modifies market and competitor analysis, since telemetry from a deployed fleet constitutes product performance evidence that no survey can replicate, which is where the service model of Fig.~\ref{fig:geaas} acquires strategic significance, a provider operating twins across many customer sites accumulating a performance evidence base that improves its development loop for each subsequent customer. That effect is a portfolio effect and is therefore not observable in a business case scoped to a single customer.

\section{Evidence from European Deployment}
\label{sec:evidence}

\subsection{Evidence Strategy and Its Limits}

The evidence reported here is drawn from publicly reported outcomes of European Union funded projects in which the author participated, supplemented by the peer-reviewed literature. It is demonstrative rather than inferential: it establishes that the architectural patterns described above have been operated in industrial and urban settings and that the reported outcomes are consistent with the claimed mechanisms, but it does not establish causal attribution to specific architectural choices. The limitation is stated explicitly because the credibility of the framework depends on the absence of overstatement, and because the field contains a surplus of promotional claims and a deficit of carefully qualified ones \cite{halsey2024}.

\subsection{RETROFEED: Digital Enablement of Variable and Circular Feedstock}

RETROFEED was an Innovation Action funded under Horizon 2020 (Grant Agreement 869939) and executed from November 2019 to October 2023, with the objective of enabling an increasingly variable, bio-based and circular feedstock in process industries through retrofitting of core equipment, implementation of an advanced monitoring and control system and decision support covering the production chain \cite{retrofeed}. Its relevance is that the stated ambition was quantified at inception in the terms that RoT requires: the demonstration covered five resource- and energy-intensive sectors, namely ceramic, cement, aluminium, steel and agrochemical, with a target average increase of 22\% in resource efficiency and 19\% in energy efficiency, and an associated reduction in costs and greenhouse gas emissions of EUR~9.3 million and 135\,kt CO\textsubscript{2} respectively \cite{retrofeed}.

\begin{figure}[!t]
\centering
\includegraphics[width=0.90\columnwidth]{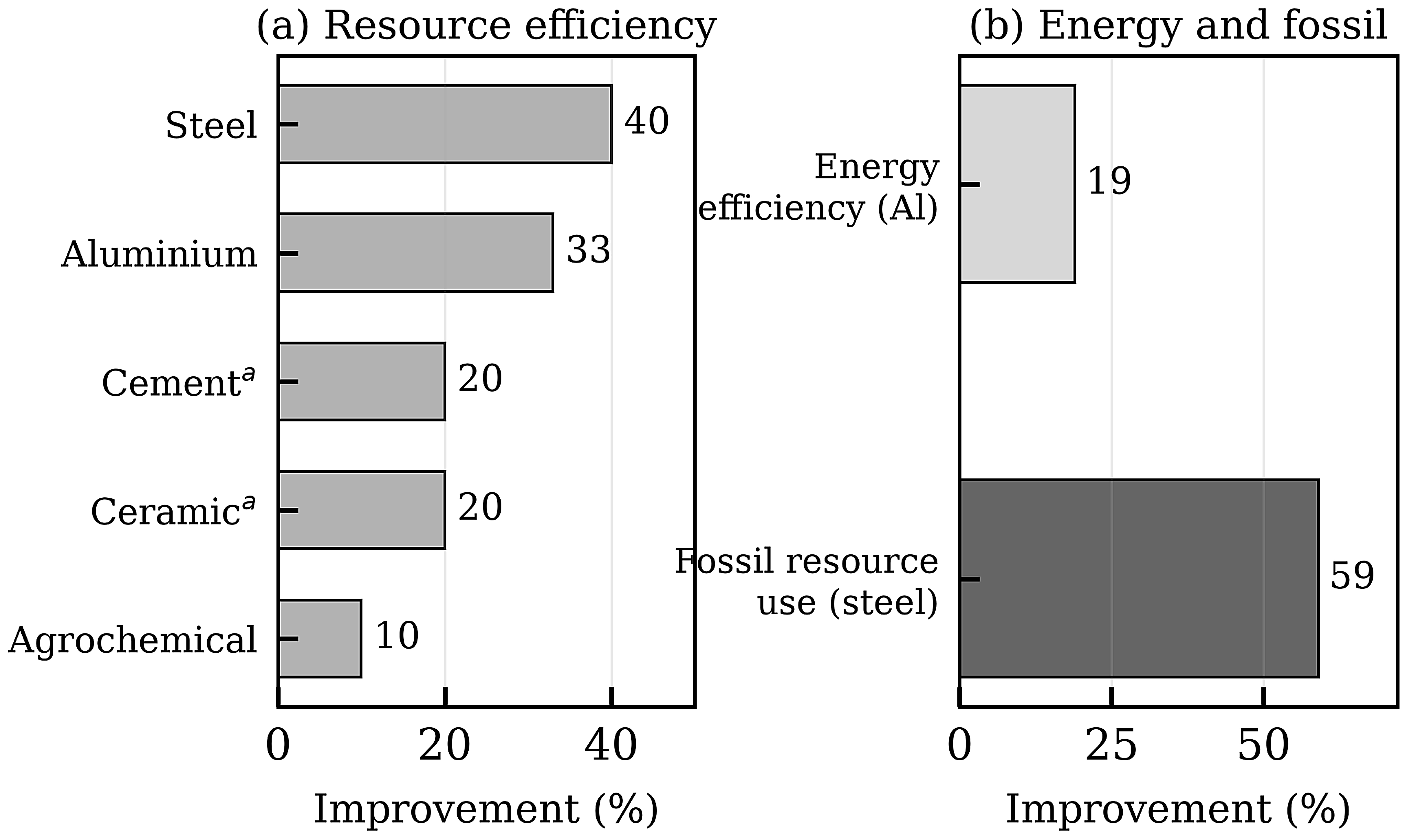}
\caption{Resource- and energy-efficiency outcomes reported for RETROFEED demonstration installations, from project reporting summarised by the European Commission \cite{retrofeed,retrofeedrib}. (a) Improvement in resource efficiency by sector; the values for ceramic and cement are reported as approximately 20\%. (b) Improvement in energy efficiency for aluminium and reduction in fossil resource use for steel. Values are as reported by the project consortium against contracted targets and have not been independently verified by the author.}
\label{fig:retrofeed}
\end{figure}

The reported outcomes are informative in respect of both magnitude and dispersion. Across six energy-intensive installations in the five sectors, resource efficiency improved by 40\% in steel, 33\% in aluminium, approximately 20\% in ceramic and cement, and 10\% in agrochemical; energy efficiency improved by 19\% in aluminium; and fossil resource use in steel decreased by 59\% \cite{retrofeedrib}. Fig.~\ref{fig:retrofeed} presents these reported values. The steel result is the most material and the most explanatory: a reduction of 59\% in fossil resource use is not attainable through control-loop optimisation but requires a change in the material basis of the process, enabled by instrumentation and decision support that rendered an alternative feedstock admissible. Three observations follow. The dispersion of outcomes confirms that benefit is strongly context-dependent and that a portfolio-level measure with explicit uncertainty is the appropriate instrument, since a single point estimate would have been incorrect for every sector. The mechanism by which digital capability created value was admissibility: the monitoring and control system did not optimise a fixed process but expanded the set of operating states that could be conducted safely, which corresponds to the optionality term of \eqref{eq:opt}, the term most frequently omitted from conventional appraisal. And the combination of physical retrofit with digital control is the general pattern, in that the twin rarely creates value in isolation.

\subsection{URBAN GreenUP: Nature-Based Solutions at City Scale}

URBAN GreenUP was funded under Horizon 2020 (Grant Agreement 730426), coordinated by CARTIF with 25 partners from nine countries, and addressed the development, application and replication of Renaturing Urban Plans, a methodology integrating city planning with nature through nature-based solutions, with the aims of mitigating climate-change effects, improving air quality and water management, and increasing urban sustainability \cite{urbangreenup}. Three front-runner cities, Valladolid, Liverpool and Izmir, validated and demonstrated the methodology, with more than one hundred nature-based solutions planned across the three, while follower cities developed their own Renaturing Urban Plans to replicate the approach \cite{urbangreenup}.

The reported outcomes relevant to this paper concern measurement rather than ecology. Nature-based solutions including noise barriers and green roofs were reported to improve water management and air quality, and attribution to individual interventions in an open urban system is correspondingly difficult, since the boundary is open, the counterfactual unobservable and the effect sizes small relative to environmental variability \cite{urbangreenup}. The response of the framework is that of Section~\ref{sec:data}: the value of the digital layer resides principally in evidencing, in establishing from retained raw observations and conformed data products that an intervention produced an effect distinguishable from noise. Evidencing capability renders replication financeable, because a follower city will not fund an intervention on the basis of an assertion. In RoT terms the benefit is dominated by $B^{\mathrm{com}}$ and $B^{\mathrm{opt}}$ rather than $B^{\mathrm{op}}$, and an appraisal counting only operational savings would have rejected a programme that proved replicable across two continents.

\subsection{Synthesis}

Table~\ref{tab:cases} synthesises the two programmes against the categories of the framework. The pattern is consistent and constitutes the central empirical claim of this paper: in both an industrial and an urban setting, the largest and most defensible contributions of the digital layer were to admissibility and to evidence rather than to the optimisation of an already-permissible operating envelope. Conventional return on investment recognises optimisation and not admissibility, and therefore undervalues the digital layer in both settings; the undervaluation is systematic rather than incidental.

\begin{table*}[!t]
\caption{Synthesis of Programme Evidence Against the Return on Technology Framework}
\label{tab:cases}
\centering
\small
\begin{tabular}{@{}>{\raggedright\arraybackslash}p{0.15\textwidth}>{\raggedright\arraybackslash}p{0.22\textwidth}>{\raggedright\arraybackslash}p{0.27\textwidth}>{\raggedright\arraybackslash}p{0.26\textwidth}@{}}
\toprule
\textbf{Dimension} & \textbf{RETROFEED \cite{retrofeed,retrofeedrib}} & \textbf{URBAN GreenUP \cite{urbangreenup}} & \textbf{Implication for the framework} \\
\midrule
Domain & Energy-intensive process industry: ceramic, cement, aluminium, steel, agrochemical. & Urban infrastructure: nature-based solutions in front-runner and follower cities. & The architectural pattern transfers across domains with different physics and different regulatory exposure. \\
Primary digital role & Advanced monitoring and control, decision support across the production chain. & Measurement, evidencing and replication of interventions in an open system. & Digital value is frequently evidentiary and enabling rather than optimising. \\
Headline reported outcome & Resource efficiency improvement of 40\% (steel), 33\% (aluminium), approximately 20\% (ceramic, cement), 10\% (agrochemical); 19\% energy efficiency improvement in aluminium; 59\% reduction in fossil resource use in steel. & More than one hundred nature-based solutions planned across three front-runner cities; reported improvements in water management and air quality from interventions including noise barriers and green roofs. & Outcome dispersion is large; portfolio-level measures with explicit uncertainty are required. \\
Dominant benefit term & $B^{\mathrm{opt}}$ through feedstock admissibility, with $B^{\mathrm{en}}$ and $B^{\mathrm{CO_2}}$ as consequences. & $B^{\mathrm{com}}$ and $B^{\mathrm{opt}}$ through evidencing and replication. & Conventional appraisal, which counts $B^{\mathrm{op}}$, would have rejected both. \\
Evidence quality & Publicly reported project outcomes against contracted impact targets. & Publicly reported project outcomes; attribution complicated by open-system boundary. & Demonstrative, not inferential; causal identification is the principal open methodological problem. \\
\bottomrule
\end{tabular}
\end{table*}

\section{Industrial Instantiation in Two Product Lines}
\label{sec:instantiation}

\subsection{Scope of the Instantiation}

The architecture described in Sections~\ref{sec:arch} and \ref{sec:data} is instantiated in two commercial product lines developed and operated by Ablny Technologies AS, Norway: an asset management line addressing energy and process assets, and an agri-food line addressing the valorisation of agri-food residues, hereafter the waste-to-value line. Both lines support engagements with stakeholders on the Norwegian Continental Shelf (NCS) and with European project partners, and both depend on interoperability with the European digital twin and data space instruments identified in Section~\ref{sec:policy}. No commercial performance data are reported; the account is architectural and is offered as practitioner evidence of the kind identified as missing in Section~\ref{sec:related}.

\subsection{Asset Management Product Line}

The business architecture of the asset management line is organised around four consumer classes: operations, responsible for production and for the tightest response requirements; maintenance and integrity, responsible for intervention planning and for the technical condition of equipment; planning, which consumes scenario capability for turnaround and portfolio decisions; and compliance, which requires reproducible evidence that inspection, maintenance and operating limits have been observed. The consumer classes correspond directly to the four requirement classes identified in Section~\ref{sec:arch}, and the architectural partition of detection, analysis, twin representation and orchestration is retained without modification. The dominant benefit terms are availability benefit $B^{\mathrm{av}}$, operational benefit $B^{\mathrm{op}}$ and compliance benefit $B^{\mathrm{com}}$: the first two arise from earlier detection of degradation and improved intervention scheduling, and the third because offshore operating environments impose reporting and verification obligations for which the twin is the natural evidentiary instrument, at low marginal cost where raw observations are retained and conformance is contracted.

\subsection{Agri-Food Waste-to-Value Product Line}

The waste-to-value line applies the same architectural core to a different business architecture, whose consumer classes are residue suppliers, conversion operations, certification and assurance bodies, and purchasers of the resulting product. Compliance benefit $B^{\mathrm{com}}$ dominates, because the value of a valorised product depends on demonstrable chain of custody, mass balance and conformity with the applicable specification; optionality benefit $B^{\mathrm{opt}}$ is the second contributor, because the capability determines which residues can be accepted and which conversion routes remain admissible as feedstock composition varies; carbon benefit $B^{\mathrm{CO_2}}$ follows from avoided emissions relative to the displaced alternative; and operational benefit $B^{\mathrm{op}}$ arises from yield and throughput improvement. The architectural correspondence is direct: the immutable raw tier corresponds to the chain-of-custody record, conformed data products to the declared specification of each material stream, and the audit trail generated by the event-mediated action path to the evidence required by certification.

The mechanism by which digital capability creates value in this line is admissibility, which is the mechanism identified in the RETROFEED evidence of Section~\ref{sec:evidence}: the platform does not optimise a fixed conversion process but expands the set of feedstock compositions and conversion routes that can be operated within specification and evidenced to a third party. Appraisal based on operational savings alone would therefore understate the value of the capability, in the same manner and for the same reason as in the industrial cases examined above.

\subsection{Shared Core and Attribution of Shared Cost}

The two lines share identity and access management, the data contract regime, the lakehouse and refinement pipeline, the event backbone, model operations, the RoT analysis component and the assurance evidence store.

This configuration makes the attribution problem of Section~\ref{sec:rot} concrete rather than theoretical. Shared cost appears in the denominator of the RoT of both lines, and a rule that assigns it to the line established first will report the second as highly profitable and the first as marginal, independently of the underlying economics. The rule adopted here is attribution by dependency: shared components are charged to the capabilities that depend on them in proportion to their consumption, and the RoT of the shared component is computed at portfolio level, which identifies the shared components as the capabilities with the highest leverage on portfolio RoT.

Interoperability with European instruments is treated as an architectural property rather than a project deliverable. Conformed data products with policy-based access control satisfy the access requirements of \cite{dataact} as a consequence of their construction; separation of authoritative external boundary conditions from internally observed data, as required by the traceability mapping of Table~\ref{tab:trace}, permits ingestion of Destination Earth products \cite{destine} without contaminating observed history; and participation in the energy data space \cite{edspace} reduces to federation across interfaces that already exist internally. The evidence status of this section is stated plainly: it reports the design of two product lines and the reasoning that connects them to the framework, it is not a controlled comparison, it contains no measured RoT values, and it establishes reduction to practice rather than causal efficacy.

\section{Results and Discussion}
\label{sec:results}

\subsection{Illustrative Quantification of the Latency Effect}

To isolate the mechanism identified in Section~\ref{sec:rot} as dominant, a capability is evaluated with parameters representative of a monitoring, control and RoT-analytics increment at an energy-intensive site. The initial investment is EUR~2.40 million, sustaining cost is EUR~0.28 million per year escalating at 2\% per annum, steady-state gross benefit is EUR~1.15 million per year, benefit ramps to steady state over five years at 25, 50, 75, 90 and 100\% of the eventual level, the discount rate is 8\% and the economic life is ten years. The parameters are stipulated for exposition and are not derived from a specific installation; the objective is to establish the sensitivity structure rather than to estimate a population value.

\begin{figure*}[!t]
\centering
\includegraphics[width=0.80\textwidth]{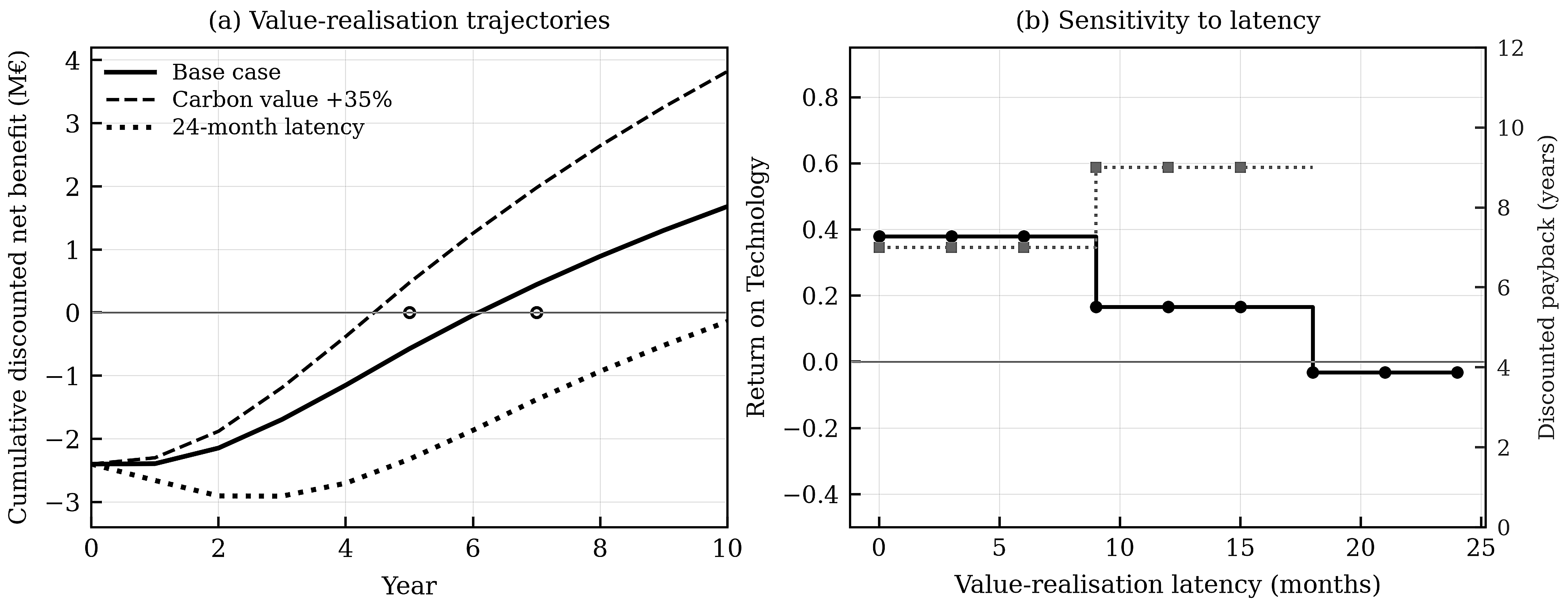}
\caption{Illustrative Return on Technology analysis for a stipulated twin-enabled monitoring, control and analytics capability (initial investment EUR~2.40 million, sustaining cost EUR~0.28 million per year escalating at 2\%, steady-state gross benefit EUR~1.15 million per year, five-year benefit ramp, discount rate 8\%, ten-year economic life). (a) Cumulative discounted net benefit for the base case, for a case in which carbon and compliance value raise gross benefit by 35\%, and for a case in which value realisation is delayed by 24 months; open circles mark the discounted payback point. (b) Return on Technology (solid, left axis) and discounted payback (dotted, right axis) as a function of value-realisation latency. Parameters are stipulated for exposition and do not describe a specific installation.}
\label{fig:illustration}
\end{figure*}

The base case yields a net present value of EUR~1.68 million, a RoT of 0.38 and a discounted payback of seven years. An increase of 35\% in gross benefit, representing the order of magnitude implied by the inclusion of carbon value and avoided compliance cost at a realistic valuation, raises net present value to EUR~3.82 million, raises RoT to 0.86 and reduces discounted payback to five years. A latency of 24 months in value realisation, with all other parameters unchanged, yields a net present value of EUR~$-0.14$ million and a RoT of $-0.03$, so that the capability no longer recovers its cost of capital within the horizon. A latency of 12 months yields a discounted payback of nine years and a RoT of 0.17. Fig.~\ref{fig:illustration} presents the trajectories and the sensitivity.

Two results warrant emphasis. First, the sensitivity to latency exceeds the sensitivity to benefit magnitude: an increase of 35\% in benefit improves RoT by 0.48, whereas a delay of 24 months reduces it by 0.41 and eliminates payback within the horizon. The asymmetry constitutes the quantitative justification for treating latency as an architectural concern rather than as a project-management variable, and it explains why governed data products, reusable model patterns and event-mediated action dominate marginal improvement in model accuracy. Second, the result is consistent with the programme evidence. In RETROFEED the benefit mechanism was admissibility of alternative feedstock, which constitutes an expansion of the feasible operating set rather than an optimisation within it \cite{retrofeedrib}; realisation of that benefit depended on instrumentation and decision support being in place before the feedstock change was attempted, and where the digital layer lagged, the physical intervention could not be operated at its design basis. The latency mechanism represented in Fig.~\ref{fig:illustration}(b) is the abstract form of that dependency.

\subsection{Architectural Determinants of Return on Technology}

Table~\ref{tab:determinants} states the architectural decisions that determine RoT and the observable by which each may be monitored, so that the framework connects a design choice to a quantity that an operator can measure after deployment rather than only assert before it.

The table makes a falsifiable claim: that the observable in the rightmost column predicts realised RoT eighteen months after approval better than the projected benefit in the business case. Testing that claim requires data that operating companies already hold.

\begin{table*}[!t]
\caption{Architectural Determinants of Return on Technology, Mechanisms and Observables}
\label{tab:determinants}
\centering
\footnotesize
\renewcommand{\arraystretch}{1.28}
\setlength{\tabcolsep}{4pt}
\begin{tabular}{@{}>{\raggedright\arraybackslash}p{0.18\textwidth}>{\raggedright\arraybackslash}p{0.35\textwidth}>{\raggedright\arraybackslash}p{0.13\textwidth}>{\raggedright\arraybackslash}p{0.22\textwidth}@{}}
\toprule
\textbf{Determinant} & \textbf{Mechanism} & \textbf{Benefit term} & \textbf{Observable to monitor} \\
\midrule
Governed data products with versioned contracts & Conformance cost grows with consumers times sources unless contracts are enforced; contracts convert quadratic sustaining cost into linear. & All terms, through cost of ownership & Number of consumers per contract; cost per conformed data product; contract change lead time \\
Immutable retention of raw data & Enables reproduction of compliance evidence and re-use by models not yet conceived. & $B^{\mathrm{com}}$, $B^{\mathrm{opt}}$ & Proportion of regulatory claims reproducible from raw tier; re-use count of historical data \\
Separation of detection from actuation & Makes assertions auditable and permits insertion of human authorisation without redesign. & $B^{\mathrm{com}}$, $B^{\mathrm{av}}$ & Proportion of automated actions with retained assertion and authorisation records \\
Event-mediated action path & Converts recommendations into replayable, auditable transactions. & $B^{\mathrm{com}}$, $B^{\mathrm{av}}$ & Replay success rate; mean time to reconstruct an incident \\
Physics-anchored, data-corrected twin & Graceful degradation under distribution shift and sparse telemetry; defensible to assurance. & $B^{\mathrm{av}}$, $B^{\mathrm{en}}$ & Performance under held-out transients; proportion of outputs attributable to a modelled mechanism \\
Scenario capability separated from operational analytics & Permits evaluation of alternatives without perturbing operations, realising optionality. & $B^{\mathrm{opt}}$ & Number of alternatives evaluated per decision; decisions changed by scenario evidence \\
Deliberate edge-cloud partition & Sustaining cost scales with node count at the edge while benefit does not. & Cost of ownership & Cost per edge node; proportion of inference executed at edge without latency justification \\
Economics computed inside the platform & Appraisal remains current as prices, valuation and performance change; measurement and verification becomes a by-product. & All terms, through measurement & Frequency of RoT refresh; share of benefit metered rather than asserted \\
\bottomrule
\end{tabular}
\end{table*}

\subsection{Threats to Validity}

The threats to validity are threefold. The programme evidence is reported by project consortia to a funding authority rather than by independent evaluators, and neither project was designed as a controlled experiment, so reported changes cannot be attributed with confidence to digital interventions in isolation; both combined digital enablement with physical intervention, which is why the digital contribution is treated as enabling rather than causal, and since the sample comprises two cases in different domains the synthesis in Table~\ref{tab:cases} is an existence argument rather than a generalisation. The instantiation of Section~\ref{sec:instantiation} is reported by the organisation that operates it and contains no measured outcomes, establishing reduction to practice rather than efficacy. And the quantification of Fig.~\ref{fig:illustration} uses stipulated parameters, so its conclusions concern the sensitivity structure rather than the level of any particular value, which is the claim on which the argument depends.

\section{Limitations and Research Roadmap}
\label{sec:limits}

Three limitations bound the present contribution. The framework provides a measure and an architecture but not an identification strategy; it does not by itself establish that adoption of the architecture causes higher RoT. The benefit decomposition of \eqref{eq:benefit} requires inputs, comprising carbon valuation, compliance counterfactual and scenario probabilities, that are organisationally contested and frequently established by negotiation rather than estimation, and rendering them explicit improves transparency without resolving the disagreement. Optionality valuation depends on a scenario set that is itself a judgement, so a narrow set will understate optionality. And the obligations traced in Table~\ref{tab:trace} are those in force at the time of writing, so transposition into national law and implementing acts will alter operational detail; the architecture responds to the underlying requirement, namely auditable evidence, interoperable access and demonstrable oversight, rather than to a procedural specification.

Four lines of work would materially strengthen the field. Causal evaluation with staged rollout is the most valuable, since organisations deploying twins across a fleet possess a natural experiment in which metered operational data permit difference-in-differences and synthetic-control designs, requiring no new technology, only the discipline to pre-register the comparison. Empirical latency benchmarks would permit the sensitivity result of Fig.~\ref{fig:illustration} to be calibrated on observation rather than stipulation, since latency is measurable and currently unmeasured. A standardised reporting convention for RoT, comprising boundary statement, benefit decomposition, uncertainty treatment and latency measurement, would render claims comparable across organisations and constrain vendor assertions. And the economics of federated twins remain poorly understood: \cite{edspace} provides the governance frame and \cite{dataact} the access right, but the cost structure of federation relative to consolidation, and the manner in which asset-level twins consume externally curated boundary conditions supplied by Destination Earth \cite{destine}, are open empirical questions bearing directly on RoT.

\section{Conclusion}
\label{sec:conclusion}

This paper has addressed a methodological bias rather than a technology: digital enabling capability in energy systems is appraised as though it were a discrete asset, so that benefits arising from reuse, optionality and avoided compliance cost are omitted, and costs arising from deficient architecture are attributed to the use case rather than to the design. The correction proposed is Return on Technology, a discounted, portfolio-level measure per unit of technology expenditure, with benefit decomposed into operational, energy, carbon, compliance, availability and optionality components, reported as a distribution and paired with an explicit measurement of value-realisation latency. The measure is paired with a TOGAF-aligned reference architecture in which each architectural element is traceable to an obligation arising from European Union law, which renders the economic consequence of an architectural decision observable before the decision is taken.

Three findings follow. First, latency rather than magnitude dominates the economics of twin-enabled capability: in the stipulated illustration an increase of 35\% in benefit improves RoT by 0.48, whereas a delay of 24 months reduces it by 0.41 and eliminates payback within a ten-year horizon. Second, in both the industrial and the urban evidence examined, the principal contribution of the digital layer was to admissibility and to evidence rather than to optimisation, which implies that conventional appraisal has systematically undervalued the capabilities that European law now requires. Third, compliance by design is the most reliable early source of quantifiable benefit, because it is timetable-driven, of low variance and satisfied at low marginal cost by an architecture that retains raw observations, conforms data to contracts and mediates action through an auditable path.

The wider implication concerns delivery of the energy transition. The binding Union targets for renewable penetration and energy efficiency, its trajectory towards a zero-emission building stock, its rules on access to machine-generated data and its classification of artificial intelligence in critical infrastructure each presuppose a digital layer capable of measurement, evidence and attestation. That layer will be constructed either as a sequence of disconnected projects, each justified in isolation and each accumulating architectural debt, or as a governed capability whose value compounds, and the difference is determined in architecture review, before it becomes observable in a profit and loss account.

\section*{Nomenclature}

{\small\begin{description}
\item[$B_t$] Incremental benefit attributable to a technology capability in period $t$
\item[$B^{\mathrm{op}}$] Operational benefit component
\item[$B^{\mathrm{en}}$] Energy benefit component
\item[$B^{\mathrm{CO_2}}$] Carbon benefit component
\item[$B^{\mathrm{com}}$] Compliance benefit component
\item[$B^{\mathrm{av}}$] Availability benefit component
\item[$B^{\mathrm{opt}}$] Optionality benefit component
\item[$C_t$] Incremental operating and sustaining cost in period $t$
\item[$I_0$] Initial investment in a technology capability
\item[$k$] Index of technology capability
\item[$P^{*}$] Discounted payback period
\item[$p_s$] Probability of scenario $s$
\item[$r$] Discount rate
\item[$\mathrm{RoT}$] Return on Technology, defined in \eqref{eq:rot}
\item[$T$] Economic life of a capability, in periods
\item[$\mathcal{U}(k)$] Portfolio of use cases served by capability $k$
\item[$\beta$] Steady-state benefit rate of a capability
\item[$\Delta V_{s,t}$] Incremental value in period $t$ under scenario $s$
\item[$\phi$] Benefit ramp function
\item[$\rho$] Return on Technology threshold for funding
\item[$\tau$] Value-realisation latency, in periods
\end{description}}

\section*{Acknowledgement}

The author acknowledges the consortia of the RETROFEED and URBAN GreenUP projects, whose published results are used here as evidence, and the participants in master-class programmes at Istanbul Technical University and the University of Stavanger. Responsibility for the interpretation rests with the author alone.

\balance
\bibliographystyle{IEEEtran}
\bibliography{refs}

@misc{greendeal,
  author = {{European Commission}},
  title = {The {European} {Green} {Deal}},
  howpublished = {Communication COM(2019) 640 final, Brussels},
  year = {2019},
  note = {[Online]. Available: \url{https://eur-lex.europa.eu/legal-content/EN/TXT/?uri=CELEX:52019DC0640}}
}

@misc{red3,
  author = {{European Parliament and Council of the European Union}},
  title = {Directive ({EU}) 2023/2413 amending Directive ({EU}) 2018/2001, Regulation ({EU}) 2018/1999 and Directive 98/70/{EC} as regards the promotion of energy from renewable sources},
  howpublished = {Off. J. Eur. Union, L 2413},
  year = {2023},
  note = {[Online]. Available: \url{https://eur-lex.europa.eu/eli/dir/2023/2413}}
}

@misc{eed,
  author = {{European Parliament and Council of the European Union}},
  title = {Directive ({EU}) 2023/1791 on energy efficiency and amending Regulation ({EU}) 2023/955 (recast)},
  howpublished = {Off. J. Eur. Union, L 231},
  year = {2023},
  note = {[Online]. Available: \url{https://eur-lex.europa.eu/eli/dir/2023/1791/oj/eng}}
}

@misc{epbd,
  author = {{European Parliament and Council of the European Union}},
  title = {Directive ({EU}) 2024/1275 on the energy performance of buildings (recast)},
  howpublished = {Off. J. Eur. Union, L 1275},
  year = {2024},
  note = {[Online]. Available: \url{https://eur-lex.europa.eu/eli/dir/2024/1275/oj/eng}}
}

@misc{dataact,
  author = {{European Parliament and Council of the European Union}},
  title = {Regulation ({EU}) 2023/2854 on harmonised rules on fair access to and use of data ({Data} {Act})},
  howpublished = {Off. J. Eur. Union, L 2854},
  year = {2023},
  note = {[Online]. Available: \url{https://eur-lex.europa.eu/eli/reg/2023/2854/oj/eng}}
}

@misc{aiact,
  author = {{European Parliament and Council of the European Union}},
  title = {Regulation ({EU}) 2024/1689 laying down harmonised rules on artificial intelligence ({Artificial} {Intelligence} {Act})},
  howpublished = {Off. J. Eur. Union, L 1689},
  year = {2024},
  note = {[Online]. Available: \url{https://eur-lex.europa.eu/eli/reg/2024/1689/oj/eng}}
}

@misc{nzia,
  author = {{European Parliament and Council of the European Union}},
  title = {Regulation ({EU}) 2024/1735 establishing a framework of measures for strengthening {Europe}'s net-zero technology manufacturing ecosystem ({Net}-{Zero} {Industry} {Act})},
  howpublished = {Off. J. Eur. Union, L 1735},
  year = {2024},
  note = {[Online]. Available: \url{https://eur-lex.europa.eu/eli/reg/2024/1735/oj/eng}}
}

@misc{digitalise,
  author = {{European Commission}},
  title = {Digitalising the energy system --- {EU} action plan},
  howpublished = {Communication COM(2022) 552 final, Strasbourg},
  year = {2022},
  note = {[Online]. Available: \url{https://eur-lex.europa.eu/legal-content/EN/TXT/?uri=CELEX:52022DC0552}}
}

@misc{destine,
  author = {{European Commission}},
  title = {Destination {Earth} ({DestinE}) --- digital model of the earth},
  howpublished = {Directorate-General for Communications Networks, Content and Technology},
  year = {2024},
  note = {[Online]. Available: \url{https://digital-strategy.ec.europa.eu/en/policies/destination-earth}}
}

@techreport{edspace,
  author = {{Directorate-General for Energy, European Commission}},
  title = {Common {European} {Energy} {Data} {Space}},
  institution = {European Commission},
  year = {2023},
  type = {Study},
  note = {[Online]. Available: \url{https://energy.ec.europa.eu/publications/common-european-energy-data-space_en}}
}

@misc{retrofeed,
  author = {{European Commission}},
  title = {Implementation of a smart {RETROfitting} framework in the process industry towards its operation with variable, biobased and circular {FEEDstock} ({RETROFEED}), Grant Agreement 869939},
  howpublished = {CORDIS, Horizon 2020},
  year = {2023},
  note = {[Online]. Available: \url{https://cordis.europa.eu/project/id/869939}}
}

@misc{urbangreenup,
  author = {{European Commission}},
  title = {New strategy for re-naturing cities through nature-based solutions ({URBAN} {GreenUP}), Grant Agreement 730426},
  howpublished = {CORDIS, Horizon 2020},
  year = {2023},
  note = {[Online]. Available: \url{https://cordis.europa.eu/project/id/730426}}
}

@misc{retrofeedrib,
  author = {{European Commission}},
  title = {Tailor-made solutions for retrofitting of processes improve sustainability in diverse process industries},
  howpublished = {CORDIS Results in Brief, Project 869939},
  year = {2023},
  note = {[Online]. Available: \url{https://cordis.europa.eu/article/id/451079-tailor-made-solutions-for-retrofitting-of-processes-improve-sustainability-in-diverse-pro}}
}

@article{tao2019,
  author = {F. Tao and H. Zhang and A. Liu and A. Y. C. Nee},
  title = {Digital twin in industry: State-of-the-art},
  journal = {IEEE Trans. Ind. Informat.},
  volume = {15},
  number = {4},
  pages = {2405--2415},
  year = {2019},
  doi = {10.1109/TII.2018.2873186}
}

@article{tao2017,
  author = {F. Tao and M. Zhang},
  title = {Digital twin shop-floor: A new shop-floor paradigm towards smart manufacturing},
  journal = {IEEE Access},
  volume = {5},
  pages = {20418--20427},
  year = {2017}
}

@article{rasheed2020,
  author = {A. Rasheed and O. San and T. Kvamsdal},
  title = {Digital twin: Values, challenges and enablers from a modeling perspective},
  journal = {IEEE Access},
  volume = {8},
  pages = {21980--22012},
  year = {2020},
  doi = {10.1109/ACCESS.2020.2970143}
}

@article{fuller2020,
  author = {A. Fuller and Z. Fan and C. Day and C. Barlow},
  title = {Digital twin: Enabling technologies, challenges and open research},
  journal = {IEEE Access},
  volume = {8},
  pages = {108952--108971},
  year = {2020},
  doi = {10.1109/ACCESS.2020.2998358}
}

@article{fahim2022,
  author = {M. Fahim and V. Sharma and T.-V. Cao and B. Canberk and T. Q. Duong},
  title = {Machine learning-based digital twin for predictive modeling in wind turbines},
  journal = {IEEE Access},
  volume = {10},
  pages = {14184--14194},
  year = {2022},
  doi = {10.1109/ACCESS.2022.3147602}
}

@article{stadtmann2023,
  author = {F. Stadtmann and A. Rasheed and T. Kvamsdal and others},
  title = {Digital twins in wind energy: Emerging technologies and industry-informed future directions},
  journal = {IEEE Access},
  volume = {11},
  pages = {110762--110795},
  year = {2023},
  doi = {10.1109/ACCESS.2023.3321320}
}

@article{digiwind2024,
  title = {{DigiWind} --- an open-source digital twin framework for wind energy systems},
  journal = {IEEE Access},
  volume = {12},
  year = {2024}
}

@inproceedings{spe211105,
  author = {I. Vorobev and T. Koshkin and M. Prokopev and Y. Rakhmangulov and S. Kombarov},
  title = {Digital twin application for boosting oil production, predictive analytics of asset integrity and mid-term forecasting of field performance},
  booktitle = {Proc. Abu Dhabi Int. Petroleum Exhib. Conf. (ADIPEC)},
  address = {Abu Dhabi, UAE},
  year = {2022},
  doi = {10.2118/211105-MS}
}

@inproceedings{spe202795,
  author = {P. Bimastianto and others},
  title = {Digital twin implementation on current development drilling, benefits and way forward},
  booktitle = {Proc. Abu Dhabi Int. Petroleum Exhib. Conf. (ADIPEC)},
  address = {Abu Dhabi, UAE},
  year = {2020},
  doi = {10.2118/202795-MS}
}

@article{spe214357,
  title = {Case study of the use of a digital twin for leak detection and quantification in underground gas storage wells},
  journal = {SPE J.},
  volume = {28},
  number = {5},
  pages = {2415--2424},
  year = {2023},
  doi = {10.2118/214357-PA}
}

@inproceedings{spe215990,
  title = {Enhancing digital twin accuracy for energy efficiency and decarbonization},
  booktitle = {Proc. Abu Dhabi Int. Petroleum Exhib. Conf. (ADIPEC)},
  address = {Abu Dhabi, UAE},
  year = {2023},
  doi = {10.2118/215990-MS}
}

@inproceedings{spe216731,
  author = {O. Kobzar and others},
  title = {A new approach to creating a digital twin of well for production monitoring in {Western} {Siberia} fields},
  booktitle = {Proc. Abu Dhabi Int. Petroleum Exhib. Conf. (ADIPEC)},
  address = {Abu Dhabi, UAE},
  year = {2023},
  doi = {10.2118/216731-MS}
}

@article{halsey2024,
  author = {T. Halsey},
  title = {A grand challenge: Digital transformation for the upstream oil and gas industry},
  journal = {J. Petroleum Technol.},
  year = {2024},
  note = {[Online]. Available: \url{https://jpt.spe.org/a-grand-challenge-digital-transformation-for-the-upstream-oil-and-gas-industry}}
}

@inproceedings{brannon2009,
  author = {H. D. Brannon and T. R. Starks},
  title = {Maximizing return on fracturing investment by using ultra-lightweight proppants to optimize effective fracture area: Can less really deliver more?},
  booktitle = {Proc. SPE Hydraulic Fracturing Technology Conf.},
  address = {The Woodlands, TX, USA},
  year = {2009},
  month = jan,
  note = {Paper SPE-119385-MS},
  doi = {10.2118/119385-MS}
}

\end{document}